\documentclass[conference,letterpaper]{IEEEtran}
\IEEEoverridecommandlockouts

\usepackage[T1]{fontenc}
\usepackage{cite}
\usepackage{amsmath,amssymb}
\usepackage{graphicx}
\usepackage{booktabs}
\usepackage{array}
\usepackage[table]{xcolor}
\usepackage{tikz}
\usetikzlibrary{arrows.meta,calc,decorations.pathreplacing}
\usepackage{pgfplots}
\pgfplotsset{compat=1.18}
\usepackage[hidelinks]{hyperref}
\usepackage{xurl}

\definecolor{cSW}{HTML}{257DE0}     % MicroBlaze software + control
\definecolor{cMove}{HTML}{F47230}   % AXI4-Lite data movement
\definecolor{cSCE}{HTML}{00B894}    % SCE busy
\definecolor{cIP}{HTML}{CCE3FD}     % custom IP fill

\newcommand{\RepoURL}{https://github.com/ayan-biswas0412/neuroedge-soc}
\newcommand{\RepoCommit}{af193dd}   % commit checked for this report; update if you push again

\newcommand{\sce}{SCE}
\newcommand{\ms}{\,ms}
\newcommand{\lt}{\ensuremath{\log_2}}

\begin{document}
\bstctlcite{IEEEexample:BSTcontrol}

\title{NeuroEdge SoC: Characterizing Latency--Resource Trade-offs of HW/SW
Partitioning in a CNN-Based EEG Seizure Detector%
\thanks{Final project, ECE 695SOC System-on-Chip Design, Purdue University, Fall 2026.}}

\author{\IEEEauthorblockN{Sarthak Antal\textsuperscript{*} and Ayan Biswas\textsuperscript{*}%
\thanks{\textsuperscript{*}Both authors contributed equally to this work.}}
\IEEEauthorblockA{Elmore Family School of Electrical and Computer Engineering, Purdue University, West Lafayette, IN, USA\\
}}

\maketitle

% =====================================================================
\begin{abstract}
Continuous seizure detection needs one decision per second from
multichannel EEG, so data movement and duty cycle matter as much as
arithmetic throughput. We present NeuroEdge SoC, a MicroBlaze-based system on
a Spartan-7 XC7S50 (Real Digital Urbana board) that runs a 17,814-parameter
squeeze-and-excitation CNN on 18-channel EEG, and use it to characterize how
the hardware/software (HW/SW) boundary trades latency against resources.
Because the short-time Fourier transform is a strided convolution, one
16-lane shared convolution engine (\sce{}) in SystemVerilog serves both the
spectral front end and the CNN. Four partitions (C0--C3) run on one
bitstream at 100\,MHz. On the board, the median decision latency falls from
1,218.0\ms{} (all software) to 540.8\ms{} (2.25$\times$), with alarms
identical to the software reference on all 448 decisions over four CHB-MIT
recordings. Cycle-level attribution shows the \sce{} busy for only 2.97\ms{}
per decision: AXI4-Lite programmed I/O ($\approx$57 CPU cycles per word) and
the remaining software set the latency and bound this partition at
3.2$\times$.
\end{abstract}


% =====================================================================
\section{Introduction}
Epilepsy monitoring is an always-on workload: a detector must turn
multichannel EEG into a decision every second, around the clock. AI
biomedical processors share a pre-processing, feature and classification
structure that calls for algorithm--hardware co-design~\cite{wei2020review};
compressed EEG models keep their accuracy but have been profiled only on GPU
and CPU platforms~\cite{roychowdhury2025bridge}, while dedicated seizure SoCs
hard-wire their feature
extractors~\cite{verma2010micropower,page2015flexible}. Spatial CNN engines
such as Eyeriss~\cite{chen2016eyeriss} and EIE~\cite{han2016eie} show that
operand movement, not arithmetic, sets efficiency; we ask the same question
at the CPU--accelerator boundary of a small SoC.

We build a compact detector and an SoC around MicroBlaze and a custom
accelerator, and measure four partitions on the same board, input, model and
threshold. The key idea is that the short-time Fourier transform (STFT) is a
strided 1-D convolution~\cite{cheuk2020nnaudio}, so one multiply--accumulate
(MAC) array runs both the front end and the CNN, as in processors that share
an array between FFT and CNN~\cite{lee2019acoustic}. Following the case-study
method of~\cite{jain2026lec13}, each partition removes the next bottleneck
found by profiling, and a web dashboard reruns the whole board campaign
(Appendix~\ref{a:web}).

% =====================================================================
\section{Application and Model}\label{s:app}
\textit{Signal chain.} Eighteen bipolar EEG channels arrive at 256\,Hz as
INT16 counts. Each channel passes a causal three-section IIR filter and a
128-point periodic-Hann STFT with a 32-sample hop; bins 1--24 become \lt{}
power. A decision sees 32 frames per channel ($18\times24\times32$): the first
is ready after 1,120 samples (4.375\,s), and each later one, 1\,s on, adds
eight frames. Each bin's real and imaginary parts are dot products of 128
samples with a windowed cosine or sine: 48 kernels applied with stride 32.

\textit{Model.} A squeeze-and-excitation (SE) CNN~\cite{hu2018senet} with
17,814 parameters: three $3\times3$ convolutions
($18\!\rightarrow\!16\!\rightarrow\!32\!\rightarrow\!32$), each with ReLU and
SE, max-pooling after the first two, global average pooling and a two-logit
head. The score is thresholded at 0.01; after an initial 10-s scoring gate, a
3-of-5 vote turns scores into an alarm. Convolutions use INT16 activations
and per-channel-scaled INT16 weights with 48-bit
sums~\cite{jacob2018quantization}; bias, ReLU, SE and pooling are float.

\textit{Data.} CHB-MIT v1.0.0
\cite{guttag2010chbmit,shoeb2009thesis,pollard2026physionet}, patient chb01,
record-level splits: training chb01\_03 and \_04 (1,489 windows, 67 ictal;
30 epochs), validation chb01\_15 (selects the epoch-21 checkpoint by average
precision, and the threshold), and held-out chb01\_26, used once with no
retuning.

% =====================================================================
\section{Python Golden Reference Model}\label{s:golden}
\textit{The model is the specification.} Before any C or RTL existed, the
whole detector ran as a Python package (\texttt{neuroedge/}: NumPy, SciPy,
PyTorch, pyEDFlib) on the CHB-MIT EDF files: EDF reading and INT16
conversion, the filter in float and fixed point, the STFT as a 1-D
convolution, \lt{}-power features with a floor at 1, the SE-CNN trained in
PyTorch with its INT16 inference version, and the alarm rule and metrics. It
froze every number format, scale, kernel and the threshold, and measured the
detection quality every later implementation must reproduce
(Table~\ref{t:float}). The held-out seizure is detected 3.375\,s after onset,
but the record also raises 66 false-alarm onsets: a one-patient research
detector, not a clinical one. The training run records its seed, PyTorch
version, splits and EDF hashes, so the reference itself is reproducible.

\begin{table}[!t]
\centering\footnotesize
\caption{Python float reference on full recordings: validation chb01\_15, held-out chb01\_26}\label{t:float}
\setlength{\tabcolsep}{5pt}
\begin{tabular}{@{}lcc@{}}
\toprule
Metric (3,590 / 2,315 scored windows) & Validation & Held-out\\
\midrule
AUROC & 0.997 & 0.980\\
Average precision & 0.769 & 0.819\\
Unsmoothed F1 at 0.01 & 0.687 & 0.283\\
False-alarm onsets (per non-ictal hour) & 2 (2.0) & 66 (107.5)\\
\bottomrule
\end{tabular}\\[1pt]
\parbox{\columnwidth}{\scriptsize Onsets counted after 3-of-5 smoothing.
Validation chose the checkpoint and threshold, so it is not independent.}
\end{table}

\textit{Block-level checks.} 34 signal-processing and 5 trained-model tests
pass. The fixed-point filter stays within one count of the float filter on
four 8,192-sample synthetic inputs (impulse, DC, 10\,+\,60\,Hz tones, random)
with no state or output saturation, and the STFT-as-convolution features stay
within 0.10\,dB (median) and 0.26\,dB (maximum) of a floating-point
spectrogram over 1,536 bins.

\textit{Carrying the reference down.} The same code exports the C model header
(weights, scales, DFT kernels, threshold) and the RTL test vectors. Native C
is compared with Python on whole recordings, RTL with the Python vectors, and
the board with the native C replay (Section~\ref{s:verif}). C1 must reproduce
C0 bit for bit; C2 and C3 quantize the spectral path, so they are held to the
reference through alarm agreement, AUROC and the maximum score difference.

% =====================================================================
\section{Workload Profiling and Partitioning}\label{s:prof}
\textit{Method.} A 64-bit free-running counter in the \sce{} (100\,MHz, read
high--low--high against rollover) splits each decision into transfer,
accelerator-busy, readback and remaining ``other'' cycles. A UART row is
accepted only if the four sum to the total, the source is the board, the
match flag is set and indices run 0--27. The clip is preloaded in DDR, so no
I/O is timed. We report the median and interpolated p95 of decisions 1--27,
decision 0 (fill and C3 kernel preload) separately, and alarms over all 28.

\textit{Profile.} A decision needs 4.20\,M MACs: 3.32\,M (79\%) in the three
convolutions and 0.88\,M in the eight new DFT frames. The all-software
baseline C0 takes 1,218.0\ms{}, longer than the 1-s hop. The firmware is
identical across partitions except for the moved stage, so the C0--C1
difference plus C1's measured bus and \sce{} time gives the software CNN
dot-product time, and the same method gives the DFT (Table~\ref{t:prof}).

\begin{table}[!t]
\centering\footnotesize
\caption{C0 profile and Amdahl bounds (board, held-out clip)}\label{t:prof}
\setlength{\tabcolsep}{4.5pt}
\begin{tabular}{@{}lrrcrr@{}}
\toprule
C0 component & ms & share & offload & bound & measured\\
\midrule
CNN conv dot products & 607.4 & 49.9\% & C1 & 2.00$\times$ & 1.60$\times$\\
Float DFT & 153.6 & 12.6\% & + C2 & 2.67$\times$ & 1.80$\times$\\
Rest of the pipeline & 457.0 & 37.5\% & C3 (part) & -- & 2.25$\times$\\
\midrule
Total & 1,218.0 & 100\% & & & \\
\bottomrule
\end{tabular}\\[2pt]
\parbox{\columnwidth}{\scriptsize Bound $=1/(1-f)$ for the cumulative
offloaded fraction $f$~\cite{amdahl1967validity}. Rest: filter, quantization,
power/\lt{}, bias/ReLU, SE, pooling, classifier, alarm, scheduling.}
\end{table}

\textit{Partition order.} Amdahl's law~\cite{amdahl1967validity} bounds the
speedup at 2.00$\times$ for the CNN and 2.67$\times$ with the DFT; we
measured 1.60$\times$ and 1.80$\times$ because each offload adds bus traffic
(147.7\ms{} in C1, 216.8\ms{} in C2). Table~\ref{t:parts} gives the sequence:
C1 moves the CNN dot products; C2 also moves the quantized DFT, re-sending
kernels every frame; C3 keeps all 48 kernels resident in BRAM, stages each
channel's samples once for three kernel groups, and computes power and \lt{}
in hardware. One bitstream implements all four; capability-gated C3 registers
leave the C0--C2 register map unchanged.

\begin{table}[!t]
\centering\footnotesize
\caption{HW/SW partitions (SW = MicroBlaze, HW = \sce{})}\label{t:parts}
\setlength{\tabcolsep}{3pt}
\begin{tabular}{@{}lcccc@{}}
\toprule
Stage & C0 & C1 & C2 & C3\\
\midrule
Filter, frame quantization & SW & SW & SW & SW\\
DFT dot products & SW float & SW float & HW & HW, resident\\
Power + \lt{} & SW float & SW float & SW float & HW, Q12\\
CNN conv dot products & SW INT16 & HW & HW & HW\\
Post-ops, classifier, alarm & SW & SW & SW & SW\\
\midrule
Data movement & -- & PIO & PIO & PIO, resident\\
\bottomrule
\end{tabular}
\end{table}

% =====================================================================
\section{Shared Convolution Engine Microarchitecture}\label{s:sce}
\begin{figure}[!t]
\centering
\begin{tikzpicture}[font=\scriptsize, >={Stealth[length=3.5pt]},
  blk/.style={draw, rounded corners=1pt, fill=gray!8, align=center, inner sep=1.5pt},
  mem/.style={draw, fill=white, align=center, inner sep=1pt},
  op/.style={draw, circle, fill=white, inner sep=0.5pt, minimum size=11pt}]
% AXI slave and control
\draw[rounded corners=1pt, fill=gray!8] (0,0) rectangle (1.45,4.25);
\node[align=center, anchor=north] at (0.725,4.2) {\textbf{AXI4-Lite}\\\textbf{slave}};
\node[align=left, anchor=north west] at (0.06,3.45) {cmd/status\\taps, lanes\\mode (C3)\\cycle count\\64-bit timer\\IDs, abort\\control FSM};
% sample bank
\node[mem, minimum width=1.7cm, minimum height=0.55cm, anchor=north west] (smp) at (1.75,4.25) {Sample bank\\$288\times$INT16};
% lane box with shadows
\foreach \d in {0.16,0.08} {\draw[fill=white, rounded corners=1pt] (1.75+\d,0+\d) rectangle (6.65+\d,3.3+\d);}
\draw[fill=cIP!60, rounded corners=1pt] (1.75,0) rectangle (6.65,3.3);
\node[anchor=north west] at (1.78,3.27) {\textbf{Lane} $l$ ($\times$16)};
\node[mem, minimum width=1.7cm, minimum height=0.62cm, anchor=west] (wb) at (1.85,2.33) {Weight bank\\$288\times$INT16};
\node[mem, minimum width=1.7cm, minimum height=0.62cm, anchor=west] (db) at (1.85,1.15) {DFT bank (C3)\\$3{\times}128{\times}$INT16};
\draw[fill=white] (3.75,2.5) -- (4.0,2.3) -- (4.0,1.14) -- (3.75,0.94) -- cycle;
\node[font=\tiny, rotate=90] at (3.87,1.72) {mode};
\node[op] (mul) at (4.5,1.72) {$\times$};
\node[draw, fill=white, minimum width=0.16cm, minimum height=0.55cm, inner sep=0pt] (preg) at (4.98,1.72) {};
\node[op] (add) at (5.45,1.72) {$+$};
\node[draw, fill=white, minimum width=0.6cm, minimum height=0.55cm, inner sep=0pt, align=center, font=\tiny] (acc) at (6.1,1.72) {acc\\48 b};
\draw[->] (wb.east) -- (3.75,2.33);
\draw[->] (db.east) -- (3.75,1.15);
\draw[->] (4.0,1.72) -- (mul.west);
\draw[->] (mul.east) -- (preg.west);
\draw[->] (preg.east) -- (add.west);
\draw[->] (add.east) -- (acc.west);
\draw[->] (acc.south) -- ++(0,-0.32) -| (add.south);
% broadcast
\draw[->, thick] (smp.east) -- (4.5,3.98) -- (mul.north);
\node[anchor=south west, font=\tiny] at (3.5,3.98) {broadcast to 16 lanes, 1 sample/cycle};
% stage braces
\draw[decorate, decoration={brace, mirror, amplitude=2pt}] (1.9,0.45) -- (4.05,0.45) node[midway, below=1pt, font=\tiny] {S1: bank read};
\draw[decorate, decoration={brace, mirror, amplitude=2pt}] (4.2,0.45) -- (5.1,0.45) node[midway, below=1pt, font=\tiny] {S2: product};
\draw[decorate, decoration={brace, mirror, amplitude=2pt}] (5.2,0.45) -- (6.5,0.45) node[midway, below=1pt, font=\tiny] {S3: accumulate};
% outputs
\node[blk, minimum width=1.6cm, minimum height=0.95cm, anchor=north west] (rb) at (7.0,3.3) {Lane sums\\$16\times$INT48\\(CNN, C2)};
\node[blk, minimum width=1.6cm, minimum height=0.95cm, anchor=south west] (pl) at (7.0,0.15) {\textbf{Power+\lt}\\(C3)\\$8\times$Q12};
\draw[->] (acc.east) -- (6.85,1.72) |- (rb.west);
\draw[->] (acc.east) -- (6.85,1.72) |- (pl.west);
\draw[->] (1.45,3.98) -- (smp.west);
\draw[->] (1.45,2.33) -- (wb.west);
\draw[->] (1.45,1.15) -- (db.west);
\node[font=\tiny, align=left, anchor=west] at (7.0,1.72) {to readback\\registers};
\end{tikzpicture}
\caption{\sce{} datapath (one of 16 lanes). Three pipeline stages give
II\,=\,1 per tap and $\mathit{taps}+2$ cycles per command. In C3 the mux
selects the resident DFT bank, and lane pairs (real, imaginary) feed the
power/\lt{} unit.}\label{f:sce}
\end{figure}
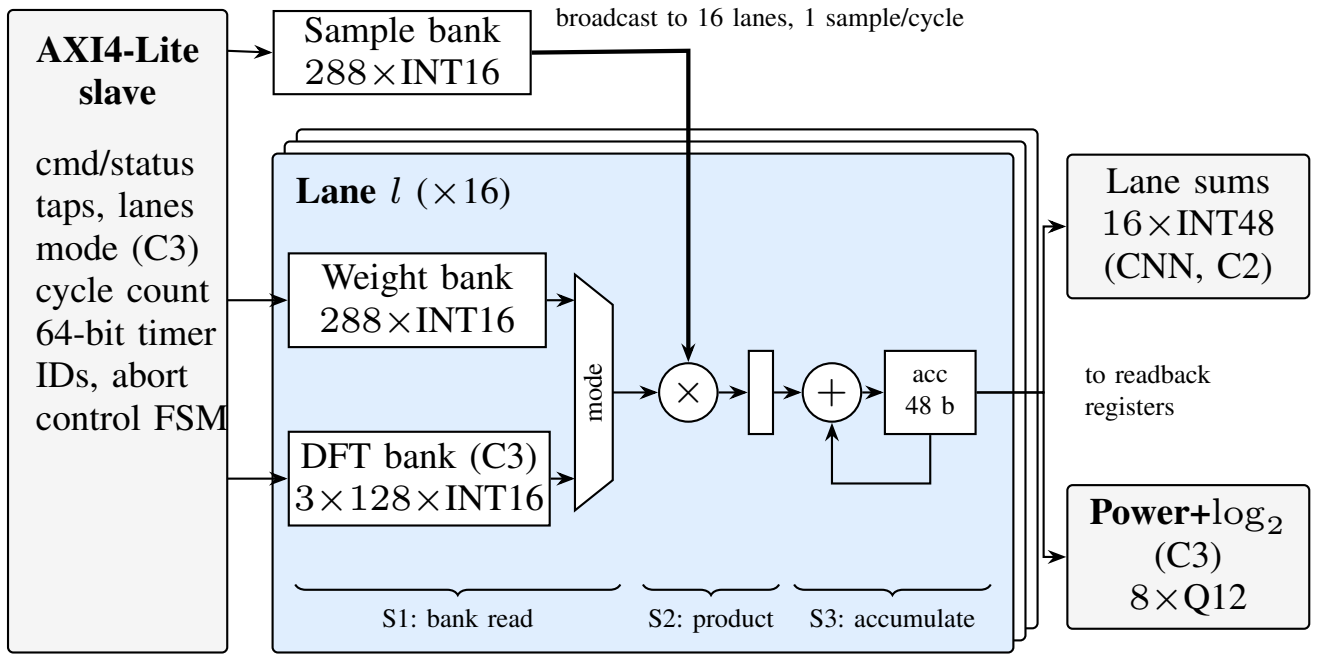

The \sce{} is hand-written SystemVerilog (Fig.~\ref{f:sce}). Our Vitis HLS
prototype (\texttt{hardware/sce\_dot.cpp}) expressed the same organization
with complete lane partitioning, an unrolled lane loop and a requested tap-loop
II of 1, but its variable trip count left the achieved interval unreported, so
we deployed RTL with an exact schedule. Its structure maps onto the HLS
optimizations the course targets:

\textit{Spatial parallelism (UNROLL 16).} Sixteen MAC lanes each multiply
INT16$\times$INT16 in a DSP48E1 and accumulate in 48 bits.
The dataflow is output-stationary: one sample per cycle is broadcast from the
288-entry sample bank to all lanes, so a command yields 16 output channels,
or 16 DFT kernels, for one input patch.

\textit{Memory partitioning (ARRAY\_PARTITION).} Sixteen independent weight
banks ($288\times$INT16) and, for C3, per-lane resident DFT banks
(3 groups $\times$ 128 taps) supply 16 operands per cycle with no port
conflicts; weights stay put for a whole output-channel group.

\textit{Pipelining (II\,=\,1).} Bank read, registered product and accumulate
overlap, so a command takes $\mathit{taps}+2$ cycles instead of the
$2\times\mathit{taps}$ of our first serial version: 414,720 $\rightarrow$
209,856 CNN cycles ($-49.4$\%), with 98.8\% lane utilization while busy
($3{,}317{,}760$ MACs $/\,(209{,}856\times16)$).

\textit{Loop-carried dependency.} The accumulation recurrence closes in one
cycle in each lane's DSP48 accumulator. A 288-tap sum of 32-bit products is
at most $288\times2^{30}$ in magnitude (41 bits), so 48 bits cannot overflow.

\textit{Power/\lt{} unit (C3).} Per bin, the unit takes a lane pair's real
and imaginary sums, applies a common right shift $s$ so both magnitudes fit
15 bits, forms $P'=\mathrm{Re}'^2+\mathrm{Im}'^2$, finds its leading one
(exponent $e$) and indexes a 256-entry table
$\mathrm{round}(4096\log_2(1+i/256))$ with the next eight bits. The Q12 output
is $4096(e+2s)+\mathrm{LUT}$, with \texttt{0x8000\_0000} for zero power;
software adds $2\log_2(\mathit{scale}/32767)$ per channel. A 16-kernel group
takes 202 cycles: 130 MAC plus 72 post-processing (9 per bin).

\textit{Interface and driver.} A 64-KiB AXI4-Lite slave at
\texttt{0x44A0\_0000} holds control, status, counters, IDs, the C3 mode and the
banks; it accepts independent AW/W channels, honors B/R back-pressure and
blocks writes and result reads while busy. The driver checks the
implementation ID, lane count and C3 capability, rejects invalid tap and lane
counts, writes one 32-bit word per 16-bit sample, and reads two words per lane
that it sign-extends to 64 bits. Table~\ref{t:sched} gives the per-decision
schedule.

\begin{table}[!t]
\centering\footnotesize
\caption{Per-decision schedule: \sce{} busy cycles and 32-bit AXI4-Lite data words}\label{t:sched}
\setlength{\tabcolsep}{3pt}
\begin{tabular}{@{}lrrr@{}}
\toprule
 & C1 & C2 & C3\\
\midrule
\multicolumn{4}{@{}l}{\textit{\sce{} busy cycles}}\\
CNN, Conv1--3$^{a}$ & 209,856 & 209,856 & 209,856\\
Spectral, 8 frames $\times$ 54 groups$^{b}$ & -- & 56,160 & 87,264\\
Total & \textbf{209,856} & \textbf{266,016} & \textbf{297,120}\\
\midrule
\multicolumn{4}{@{}l}{\textit{AXI4-Lite words}}\\
CNN samples, weights, results$^{c}$ & 263,712 & 263,712 & 263,712\\
Spectral kernels & -- & 49,152 & 0$^{d}$\\
Spectral samples & -- & 55,296 & 18,432\\
Spectral results & -- & 13,824 & 3,456\\
Total & \textbf{263,712} & \textbf{381,984} & \textbf{285,600}\\
\bottomrule
\end{tabular}\\[1pt]
\parbox{\columnwidth}{\scriptsize $^{a}$$768{\times}(162{+}2)+384{\times}(144{+}2)+96{\times}(288{+}2)$; the serial
MAC needed 414,720. $^{b}$130 cycles per group in C2, 202 in C3.
$^{c}$207,360 + 16,416 + 39,936. $^{d}$6,144 kernel words load once when C3 starts.}
\end{table}

% =====================================================================
\section{System Integration, Memory and Communication}\label{s:sys}
\begin{figure*}[!t]
\centering
\begin{tikzpicture}[font=\scriptsize, >={Stealth[length=4pt]},
  blk/.style={draw, rounded corners=1.5pt, fill=gray!8, align=center, inner sep=2pt},
  ip/.style={blk, fill=cIP, draw=cSW!70!black, line width=0.7pt},
  fut/.style={blk, dashed, fill=white, draw=gray!60, text=gray!50!black}]
\node[blk, minimum width=2.2cm, minimum height=4.9cm, anchor=south west, align=left, text width=1.95cm] (host) at (0,0)
  {\textbf{Host PC}\\(lab workstation)\\[4pt]\texttt{run.py} or web\\dashboard:\\select clip,\\check SHA-256,\\program device,\\load ELF + clip,\\log UART\\[4pt]XSDB / XSCT};
\node[blk, minimum width=1.6cm, minimum height=1.0cm] (mdm) at (4.0,4.15) {MDM\\(debug)};
\node[blk, minimum width=5.2cm, minimum height=1.2cm, fill=gray!15] (mb) at (8.3,4.15)
  {\textbf{MicroBlaze} (100\,MHz, bare-metal C11, \texttt{-O2})\\hard FPU; LMB BRAM boot vectors\\I/D caches: \texttt{0x8000\_0000}--\texttt{0x87FF\_FFFF}};
\node[blk, minimum width=3.4cm, minimum height=1.0cm, text width=3.2cm] (clk) at (13.0,4.15) {Clocking + reset:\\100\,MHz peripheral clock and synchronized reset};
\fill[gray!30] (3.2,2.95) rectangle (17.6,3.35);
\node at (14.6,3.15) {\textbf{AXI SmartConnect}};
\node[blk, minimum width=1.6cm, minimum height=1.3cm] (uart) at (4.0,1.65) {AXI\\UARTLite\\115,200\\8-N-1};
\node[blk, minimum width=1.9cm, minimum height=1.3cm] (mig) at (6.0,1.65) {MIG DDR3\\controller};
\node[ip, minimum width=7.1cm, minimum height=1.3cm, text width=6.9cm] (sce) at (10.85,1.65)
  {\textbf{\sce{}: custom SystemVerilog IP} (AXI4-Lite slave, port M02)\\64\,KiB at \texttt{0x44A0\_0000}, 16 INT16 MAC lanes\\sample bank, 16 weight banks, 64-bit cycle counter\\C3: resident DFT BRAM and power/\lt{} unit};
\node[fut, minimum width=2.9cm, minimum height=1.3cm, text width=2.7cm] (dma) at (16.15,1.65) {AXI DMA / AXI4-Stream FIFO~\cite{amd_pg021,amd_pg080}: \textit{not built}; all \sce{} traffic is PIO};
\node[blk, minimum width=2.3cm, minimum height=0.85cm, fill=white] (ddr) at (6.0,0.0) {DDR3, 128\,MiB: firmware at\\\texttt{0x8000\_0000}, clip at\\\texttt{0x8100\_0000}};
\draw[<->] (host.east |- mdm) -- node[above, align=center, font=\tiny] {JTAG\\(USB)} (mdm.west);
\draw[->] (mdm.east) -- node[above] {debug} (mb.west);
\draw[<->] (host.east |- uart) -- node[above, align=center, font=\tiny] {USB-\\UART} (uart.west);
\draw[<->] (mb.south) -- node[right] {AXI4 (cached DDR) and AXI4-Lite (uncached MMIO)} (mb.south |- 0,3.35);
\draw[<->] (uart.north) -- (uart.north |- 0,2.95);
\draw[<->] (mig.north) -- (mig.north |- 0,2.95);
\draw[<->] (sce.north) -- node[right] {AXI4-Lite, single 32-bit beats, CPU-polled} (sce.north |- 0,2.95);
\draw[<->, dashed, gray] (dma.north) -- (dma.north |- 0,2.95);
\draw[<->] (mig.south) -- (ddr.north);
\end{tikzpicture}
\caption{NeuroEdge SoC on the Urbana board (XC7S50-CSGA324-1). One AXI
SmartConnect links MicroBlaze to the DDR3 controller, the UART and the
\sce{}. No DMA engine or stream FIFO is instantiated (dashed): every \sce{}
word is CPU-issued programmed I/O. Tools: Vivado and Vitis 2023.2.}\label{f:soc}
\end{figure*}
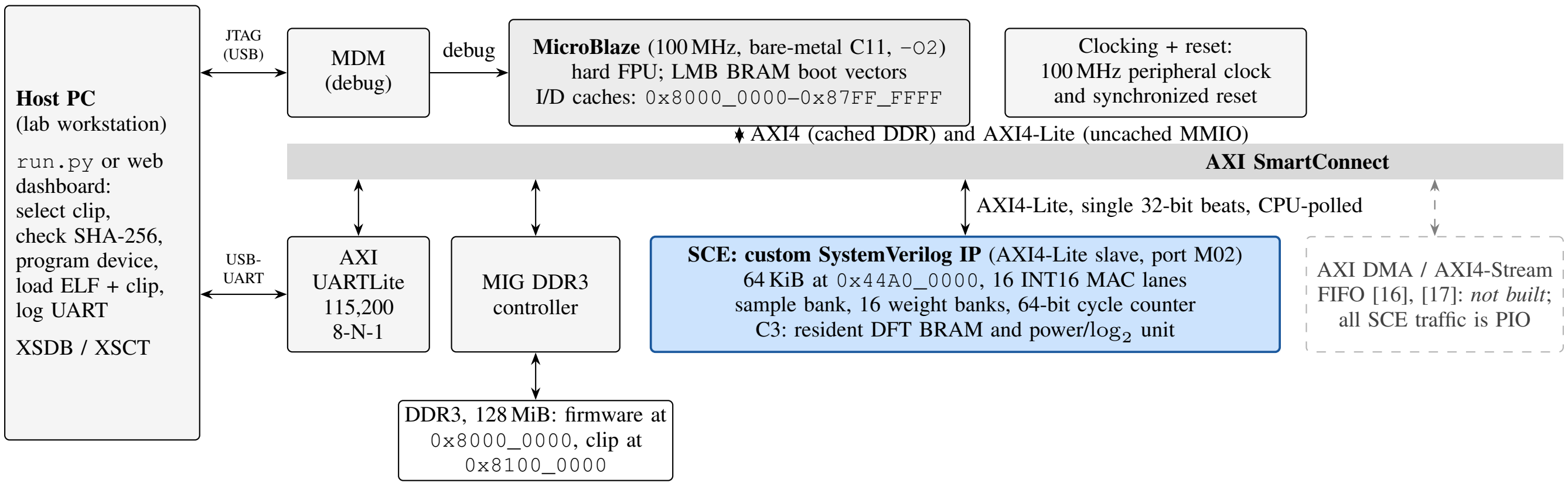

\textit{Topology.} The Tcl build imports the Urbana DDR design and adds the
\sce{} on SmartConnect port M02 (Fig.~\ref{f:soc}), next to classic
MicroBlaze~\cite{amd_ug984}, the MIG DDR3 controller and a UARTLite, all at
100\,MHz. Firmware occupies the first 16\,MiB of DDR; the replay clip starts
at \texttt{0x8100\_0000}. The course baseline names MicroBlaze~V and Vitis
HLS; this custom project uses classic MicroBlaze and RTL, and the method
carries over unchanged.

\textit{Memory hierarchy and reuse.} Caches cover only DDR, so \sce{}
registers are never cached. The \sce{} scratchpads hold the sample bank,
$\approx$9\,KiB of weight banks and, in C3, 12\,KiB of resident kernels.
Weights load once per output-channel group (16,416 words instead of 3.32\,M);
DFT kernels drop from 49,152 words per decision to 6,144 once; C3 stages
samples once for three groups. Spectral words per frame fall 81.5\% (14,784
$\rightarrow$ 2,736), yet transfer time falls only 26.3\% (187.1
$\rightarrow$ 137.8\ms{}), because CNN staging is unchanged.

\textit{Communication cost.} All \sce{} traffic is single-beat AXI4-Lite
programmed I/O (PIO). Measured transfer and readback medians divided by the
scheduled words (Table~\ref{t:sched}) give 0.55--0.57\,$\mu$s per word in
C1--C3: about 57 CPU cycles (7\,MB/s) to deliver a word the \sce{} consumes
in one cycle.

\begin{figure}[!t]
\centering
\begin{tikzpicture}[font=\scriptsize, x=0.68cm, y=1cm]
% x unit = 1,000 cycles
\def\W{9.234}\def\P{9.398}\def\R{11.222}
\draw[fill=cSW!45, draw=white] (0,0.95) rectangle (\W,1.45);
\node at (\W/2,1.2) {write 162-word input patch $\approx$9.2k cycles};
\draw[fill=gray!35, draw=white] (\W,0.95) rectangle (\P,1.45);
\draw[fill=cSW!25, draw=white] (\P,0.95) rectangle (\R,1.45);
\node at ({(\P+\R)/2},1.2) {read 32};
\node[anchor=east] at (-0.15,1.2) {CPU};
\draw[gray!60, line width=1.2pt] (0,0.45) -- (\R,0.45);
\draw[fill=cSCE, draw=cSCE] (\W,0.3) rectangle (\W+0.164,0.6);
\node[anchor=east] at (-0.15,0.45) {\sce{}};
\draw[<-] (\W+0.082,0.3) -- ++(0,-0.22) -- ++(-0.9,0) node[anchor=east] {busy 164 cycles (exact); idle otherwise};
\draw[<-] (\W+0.082,1.45) -- ++(0,0.2) node[anchor=south] {start + poll};
\draw (0,-0.25) -- (\R,-0.25);
\foreach \t/\l in {0/0,2/2k,4/4k,6/6k,8/8k,10/10k} {\draw (\t,-0.25) -- (\t,-0.31) node[below, font=\tiny] {\l};}
\node[anchor=north, font=\tiny] at (\R/2,-0.52) {cycles at 100\,MHz};
\end{tikzpicture}
\caption{One Conv1 command under the blocking PIO driver, to scale. Write
and read times are estimated as words $\times$ 57 cycles; the \sce{} time is
exact ($\mathit{taps}+2$). CPU and \sce{} never overlap.}\label{f:timing}
\end{figure}
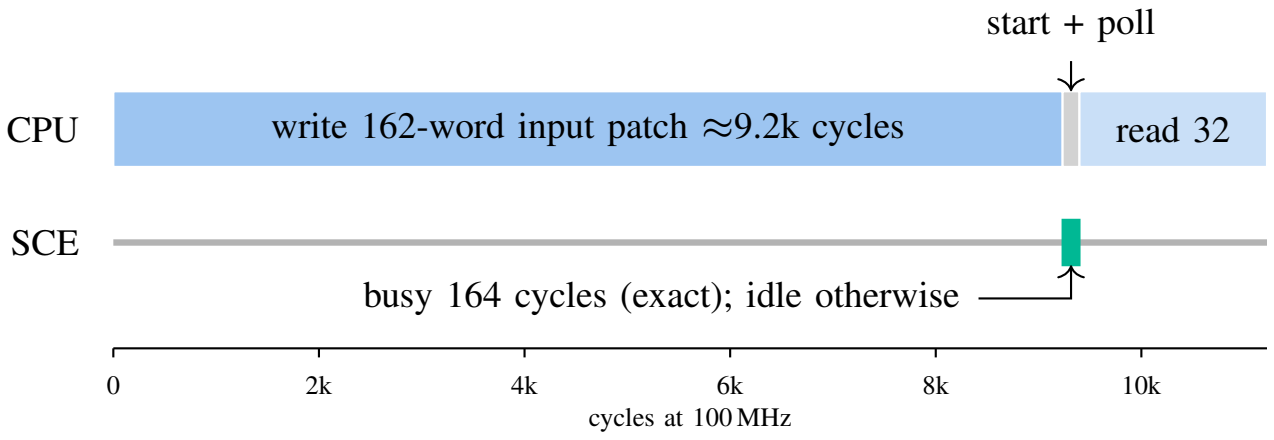

\textit{System pipelining.} The driver is blocking: write the patch, start,
poll, read two words per lane. For one Conv1 command the CPU spends
$\approx$9.2k cycles writing (162 words) and $\approx$1.8k reading (32 words)
around exactly 164 cycles of \sce{} work (Fig.~\ref{f:timing}), so CPU and
accelerator never overlap. Double-buffered banks could hide only \sce{} time ($\approx$3\ms{}
per C3 decision); the payoff needs transfers off the CPU, through AXI DMA or
AXI4-Stream bursts into ping-pong banks~\cite{amd_pg021,amd_pg080}. We chose
polling deliberately: a command lasts 130--290 cycles, comparable to interrupt
entry and exit, and PIO keeps bring-up observable word by word. Streamed
filter state and an incremental STFT ring keep the software from recomputing
the 4.375-s context.

% =====================================================================
\section{Verification and Benchmarking}\label{s:bench}
\subsection{Verification Ladder}\label{s:verif}
The Python golden model (Section~\ref{s:golden}) anchors five levels.
\textbf{V0, Python:} the golden model and its block tests.
\textbf{V1, native C} replay of all of chb01\_15 (921,600 samples per channel,
3,590 scored decisions): C0 AUROC 0.996831, equal to the Python float model,
max $|\Delta\mathrm{score}|$ 0.0003; the C2 and C3 emulations reach AUROC
0.996838 with max $|\Delta|$ 0.0022 and 0.0113, and all 3,590 alarms agree.
\textbf{V2, RTL simulation} (Icarus Verilog) against the Python vectors: 85
MAC/AXI cases and 96 C3 spectral bins, with independently delayed AW/W
handshakes, stalled B/R responses, byte strobes on negative operands (a zero
strobe must not start a command) and mid-pipeline resets; the 202-cycle group
count is exact.
\textbf{V3, implementation:} the saved routed checkpoint is reopened and
re-timed (Table~\ref{t:res}).
\textbf{V4, board:} 4 clips $\times$ 4 modes $\times$ 28 = 448 decisions. The
runner rejects unknown record IDs and tampered clips; the firmware checks C1
bit-exact against C0 online; C2/C3 alarms equal C0's; every steady window
shows the expected busy count; and an independent native C replay matches
every board alarm, with scores within $10^{-4}$.

\subsection{End-to-End Latency}
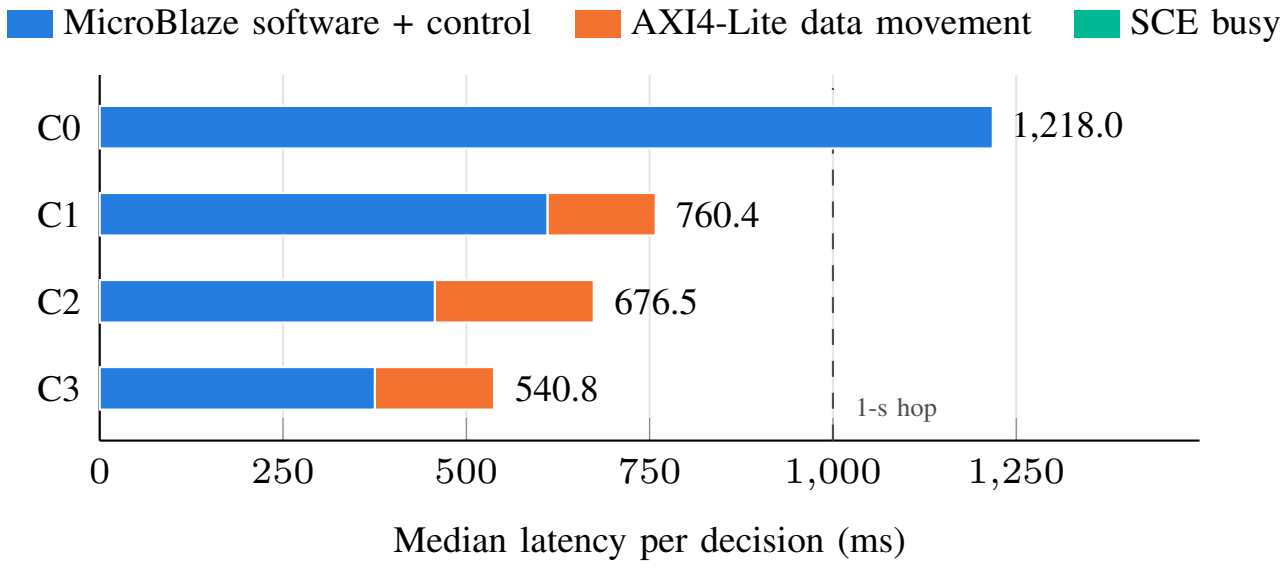
\begin{figure}[!t]
\centering
\begin{tikzpicture}
\begin{axis}[xbar stacked, width=\columnwidth, height=4.0cm, bar width=8pt,
  xmin=0, xmax=1500, ymin=-0.6, ymax=3.6, ytick={0,1,2,3},
  yticklabels={C3,C2,C1,C0}, xlabel={Median latency per decision (ms)},
  xtick={0,250,500,750,1000,1250}, tick label style={font=\scriptsize},
  label style={font=\scriptsize}, axis x line*=bottom, axis y line*=left,
  xmajorgrids, grid style={gray!20},
  legend style={at={(0.5,1.03)}, anchor=south, legend columns=3, draw=none, font=\scriptsize, /tikz/every even column/.append style={column sep=6pt}},
  legend image code/.code={\draw[#1, draw=none] (0cm,-0.08cm) rectangle (0.3cm,0.1cm);}]
\addplot[fill=cSW, draw=white] coordinates {(375.2,0) (457.0,1) (610.6,2) (1218.0,3)};
\addplot[fill=cMove, draw=white] coordinates {(162.6,0) (216.8,1) (147.7,2) (0,3)};
\addplot[fill=cSCE, draw=white] coordinates {(2.97,0) (2.66,1) (2.10,2) (0,3)};
\legend{MicroBlaze software + control, AXI4-Lite data movement, \sce{} busy}
\draw[dashed, black!70] (axis cs:1000,-0.6) -- (axis cs:1000,3.45);
\node[font=\tiny, anchor=south west, black!70] at (axis cs:1005,-0.6) {1-s hop};
\node[font=\scriptsize, anchor=west] at (axis cs:540.8,0) {540.8};
\node[font=\scriptsize, anchor=west] at (axis cs:676.5,1) {676.5};
\node[font=\scriptsize, anchor=west] at (axis cs:760.4,2) {760.4};
\node[font=\scriptsize, anchor=west] at (axis cs:1218.0,3) {1,218.0};
\end{axis}
\end{tikzpicture}
\caption{Where the time goes (board, held-out clip, medians of the measured
categories). Data movement is transfer plus readback; the \sce{} segment
(2.1--3.0\ms{}) is too thin to see.}\label{f:lat}
\end{figure}

Table~\ref{t:summary} and Fig.~\ref{f:lat} give board results on the
held-out clip, transfers included. The median falls 1,218.0 $\rightarrow$
760.4 $\rightarrow$ 676.5 $\rightarrow$ 540.8\ms{}, and p95 stays within
1.6\ms{} of the median. C1 clears the 1-s hop by $\approx$240\ms{} and C3 by
$\approx$459\ms{}; only C3's first decision (710.0\ms{}, with kernel preload)
also meets it. C2 moved 45\% more words than C1 and gained only 11\%; C3
spends 12\% more \sce{} cycles than C2 yet is 20\% faster, because it removes
bus words and CPU work.

\begin{table}[!t]
\centering\footnotesize
\caption{Board latency, held-out clip chb01\_26 (decisions 1--27; first decision separately)}\label{t:summary}
\setlength{\tabcolsep}{3.2pt}
\begin{tabular}{@{}lrrrrrr@{}}
\toprule
Mode & First & Median & p95 & Speedup & \sce{} busy & Rate\\
 & (ms) & (ms) & (ms) & vs.\ C0 & (ms) & (dec/s)\\
\midrule
C0 & 2,042.5 & 1,218.0 & 1,219.5 & 1.00$\times$ & 0 & 0.82\\
C1 & 1,584.7 & 760.4 & 761.9 & 1.60$\times$ & 2.10 & 1.32\\
C2 & 1,253.9 & 676.5 & 678.1 & 1.80$\times$ & 2.66 & 1.48\\
\rowcolor{cIP!50} C3 & 710.0 & \textbf{540.8} & 542.2 & \textbf{2.25}$\times$ & 2.97 & 1.85\\
\bottomrule
\end{tabular}\\[1pt]
\parbox{\columnwidth}{\scriptsize Rate = 1/median, a compute capacity, not a
sustained-service measurement. C1 is bit-exact with C0; C2 and C3 match all
28 C0 alarms.}
\end{table}

\subsection{Attribution and the Amdahl Ceiling}
In C3 the \sce{} is busy for 0.55\% of a decision, data movement takes 30\%
(55$\times$ the compute) and software and control 69\%. An infinitely fast
\sce{} would give 2.26$\times$; free data movement, 3.22$\times$; both,
3.25$\times$. The measured 2.25$\times$ is 70\% of this partition's ceiling.
Independently of this attribution, a measured speedup $S$ already includes
its interface overhead, so the offloaded fraction is at least $1-1/S$: 37.6\%
of C0 time for C1 and 55.6\% for C3, consistent with Table~\ref{t:prof}.
Stand-alone and in-system speedups differ sharply: the CNN dot products ran
about 290$\times$ faster ($\approx$607\ms{} in software versus 2.10\ms{}),
yet the system gained 1.60$\times$; the pipelined MAC halved \sce{} cycles
but changes a 760-ms decision by at most 0.3\%.

\subsection{Detection Across Recordings}
Table~\ref{t:rec} repeats all four modes on four 32-s clips, each starting
14\,s before an annotated seizure (a window is positive if at least 0.5\,s of
its newest second overlaps the seizure). Confusion counts are identical
across modes, and medians vary by at most 0.5\% across clips because the
schedule does not depend on the data. On the held-out clip, window-level
sensitivity is 15/17 and specificity 11/11, but zero false positives over 11
negative windows cannot establish a false-alarm rate per hour
(cf.\ Table~\ref{t:float}): these clips show equivalence, not clinical
accuracy.

\begin{table}[!t]
\centering\footnotesize
\caption{All four partitions on four recordings (chb01\_xx). Counts are identical in every mode}\label{t:rec}
\setlength{\tabcolsep}{3.5pt}
\begin{tabular}{@{}llccrrr@{}}
\toprule
Rec. & Split & Clip (s) & TP/TN/FP/FN & C0 (ms) & C3 (ms) & C3/C0\\
\midrule
03 & Train & 2982--3014 & 16/11/0/1 & 1,217.8 & 540.6 & 2.25$\times$\\
04 & Train & 1453--1485 & 17/10/1/0 & 1,216.9 & 539.7 & 2.26$\times$\\
15 & Valid. & 1718--1750 & 15/11/0/2 & 1,219.8 & 542.4 & 2.25$\times$\\
\rowcolor{cIP!50} 26 & Held-out & 1848--1880 & 15/11/0/2 & 1,218.0 & 540.8 & 2.25$\times$\\
\bottomrule
\end{tabular}\\[1pt]
\parbox{\columnwidth}{\scriptsize C1 medians span 759.3--762.0\ms{} and C2
675.2--678.2\ms{} across the four clips.}
\end{table}

\subsection{Resources and Timing}
Table~\ref{t:res} gives the Spartan-7 breakdown from the vendor reports. The
whole SoC, including MicroBlaze and the DDR3 controller, uses half of the
LUTs, and the saved routed design meets 100\,MHz with positive setup, hold and
pulse-width slack. All four modes share this single routed area point; the
dual-mode engine costs about 1.75k LUTs ($\approx$5\% of the device), 8.5 BRAM
tiles and 2 DSPs more than the CNN-only core.

\begin{table}[!t]
\centering\footnotesize
\caption{Spartan-7 XC7S50 resources and timing, final C3 build}\label{t:res}
\setlength{\tabcolsep}{4pt}
\begin{tabular}{@{}lrrr@{}}
\toprule
Resource (placed design) & Used & Available & Util.\\
\midrule
Slice LUTs$^{a}$ & 16,668 & 32,600 & 51.1\%\\
\quad LUT as logic & 14,744 & 32,600 & 45.2\%\\
\quad LUT as memory (1,376 RAM, 547 SRL) & 1,923 & 9,600 & 20.0\%\\
Slice registers & 17,695 & 65,200 & 27.1\%\\
Block RAM tiles & 36 & 75 & 48.0\%\\
DSP48E1 & 24 & 120 & 20.0\%\\
Bonded IOB & 51 & 210 & 24.3\%\\
\midrule
\sce{} core history (synthesis) & LUT & BRAM & DSP\\
\midrule
C1, serial MAC, CNN only & 494 & 8.5 & 16\\
C3, first try (LUTRAM) & 5,758 & 9 & 18\\
C3, final (BRAM) & 2,244 & 17 & 18\\
\midrule
\multicolumn{4}{@{}l}{\textit{Timing at 100\,MHz, saved routed checkpoint:}}\\
\multicolumn{4}{@{}l}{setup WNS $+0.194$\,ns (TNS 0), hold WHS $+0.019$\,ns,}\\
\multicolumn{4}{@{}l}{pulse width $+0.187$\,ns, 0 failing endpoints.}\\
\bottomrule
\end{tabular}\\[1pt]
\parbox{\columnwidth}{\scriptsize $^{a}$Routed record; the placed report
counts 16,667 (= 14,744 + 1,923). Also 427 F7 muxes, 7 BUFG, 2 MMCM,
1 PLL. The C1 SoC (routed, Nov.\ 14) used 15,444 LUTs, 16,681 FFs, 27.5 BRAM
and 22 DSPs.}
\end{table}

% =====================================================================
\section{Design-Space Exploration}\label{s:dse}
\begin{figure}[!t]
\centering
\begin{tikzpicture}
\begin{axis}[width=\columnwidth, height=4.3cm, xmin=-350, xmax=6600, ymin=450, ymax=1320,
  xlabel={\sce{} core LUTs (synthesis)}, ylabel={Median latency (ms)},
  tick label style={font=\scriptsize}, label style={font=\scriptsize},
  axis x line*=bottom, axis y line*=left, grid=major, grid style={gray!20},
  scaled x ticks=false, xtick={0,1000,2000,3000,4000,5000,6000},
  xticklabel style={/pgf/number format/1000 sep={,}}]
\addplot[cSW!60, thin, dashed] coordinates {(0,1218) (494,676.5) (2244,540.8)};
\addplot[only marks, mark=*, mark size=2.2pt, cSW] coordinates {(0,1218.0) (494,676.5) (2244,540.8)};
\addplot[only marks, mark=o, mark size=2.2pt, gray, thick] coordinates {(494,760.4) (5758,540.8)};
\node[font=\scriptsize, anchor=west] at (axis cs:150,1218) {C0, software only};
\node[font=\scriptsize, anchor=west, gray!40!black] at (axis cs:600,770) {C1 (dominated by C2)};
\node[font=\scriptsize, anchor=east] at (axis cs:400,670) {C2};
\node[font=\scriptsize, anchor=south west] at (axis cs:2300,558) {C3, BRAM (selected)};
\node[font=\scriptsize, anchor=south, align=center, gray!40!black] at (axis cs:5600,565) {C3, LUTRAM\\(dominated)};
\end{axis}
\end{tikzpicture}
\caption{Latency versus accelerator area. Filled: Pareto-optimal; hollow:
dominated; dashed: Pareto front. Latencies are board medians on the final
bitstream. C1 and C2 share the CNN-only serial core (8.5 BRAM tiles); C3 uses
17 (BRAM) or 9 (LUTRAM) tiles. C3-LUTRAM assumes the same 202-cycle schedule
(not separately routed or timed on the board).}\label{f:dse}
\end{figure}
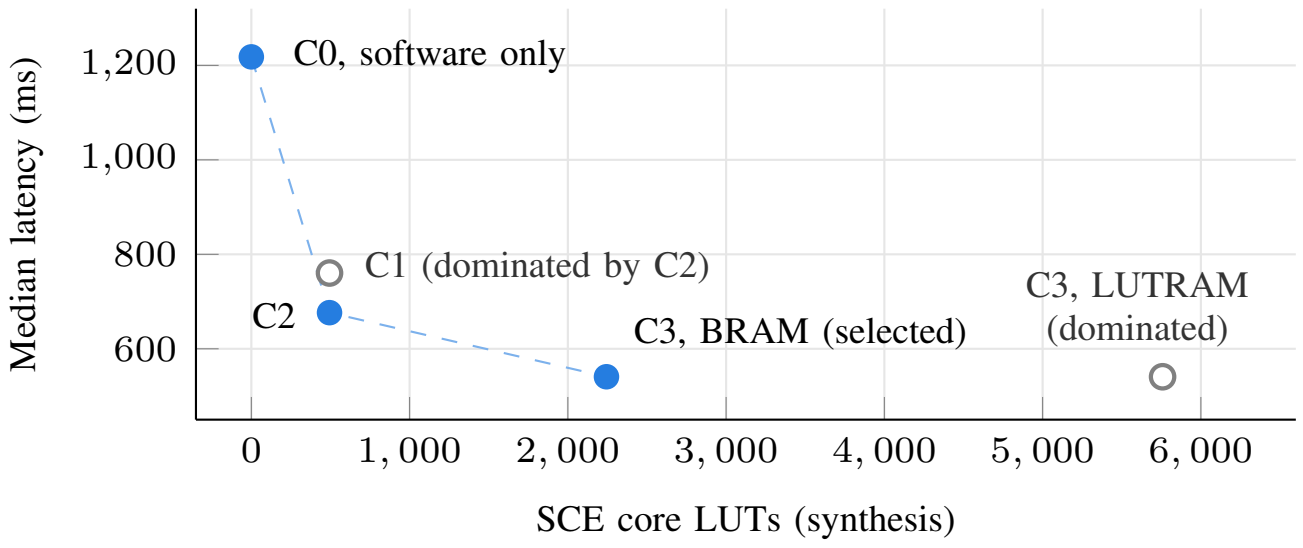

We explored three axes, each synthesized or measured (Fig.~\ref{f:dse}).
\textit{Partition split:} four configurations on one bitstream, 1,218
$\rightarrow$ 760 $\rightarrow$ 677 $\rightarrow$ 541\ms{}.
\textit{MAC microarchitecture:} serial ($2\times\mathit{taps}$) versus
pipelined ($\mathit{taps}+2$) halves CNN cycles but moves a C1 decision by
at most 0.3\%, because the \sce{} is not the bottleneck. \textit{Memory
mapping of the resident kernels:} the first C3 shared one read register
between the resident and legacy RAMs, so Vivado built distributed RAM (5,758
core LUTs, 9 BRAM tiles); separate synchronous read ports let it infer block
RAM (2,244 LUTs, 17 tiles): 3,514 LUTs saved for 8 tiles.

C0, C2 and C3-BRAM form the Pareto front of latency against \sce{} LUTs: C1
is dominated by C2 (same hardware, 11\% faster) and C3-LUTRAM by C3-BRAM in
LUTs. We selected C3-BRAM, the lowest latency; its 8.5 extra BRAM tiles fit
(36 of 75 used).

% =====================================================================
\section{Discussion} Our proposal model predicted 184\ms{} for C0
and 30$\times$ for C3, assuming an INT8 FFT baseline, 16 cycles per PIO word
and a DMA mover; the board gives 1,218\ms{}, $\approx$57 cycles per word and
2.25$\times$. As in~\cite{jain2026lec13}, the kernel-to-system gap is
communication and software, not arithmetic. What paid off in C3 was the
lifetime of the coefficients and the width of the returned result, not more
MACs.

\textit{Limitations.} One patient; 32-s clips chosen around seizures; the
full-recording benchmark (50 warm-up and 200 timed decisions per mode), a
30-minute real-time run and isolated per-stage CPU timers are not yet
measured; PIO only.

\textit{Next steps, by measured C3 time.} (1) Software, $\approx$375\ms{}:
fixed-point filter; bias/ReLU, SE and pooling on the \sce{}. (2) Data
movement, $\approx$163\ms{}: AXI DMA or AXI4-Stream bursts into ping-pong
banks with interrupt completion, toward the 3.2$\times$ ceiling. (3) \sce{}
compute, $\approx$3\ms{}: lane count and INT8.

% =====================================================================
\section{Conclusion}
NeuroEdge SoC runs a CNN seizure detector on a Spartan-7 SoC in four HW/SW
partitions from one bitstream. Three profile-guided moves of the boundary cut
the median decision latency from 1,218.0 to 540.8\ms{} (2.25$\times$) with
identical alarms on all 448 board decisions, using half of the LUTs at
100\,MHz. The accelerator is busy under 1\% of each decision, so the next
1.4$\times$ to the measured ceiling lies in data movement and software.

% =====================================================================
\appendix
\subsection{Reproducible Project Archive}\label{a:repro}
{\raggedright Public repository: \url{\RepoURL} (commit \RepoCommit), built with Vivado,
Vitis and XSCT 2023.2, \texttt{mb-gcc}, Python 3.13 and Icarus Verilog.
\textit{Accelerator:} RTL in \texttt{hardware/rtl/}, test bench in
\texttt{hardware/tb/}, HLS prototype and directives in
\texttt{hardware/sce\_dot.cpp} and \texttt{run\_hls.tcl}.
\textit{Block design:} \texttt{hardware/vivado/build\_c1.tcl} builds it from Tcl,
with \texttt{close\_timing.tcl}, \texttt{verify\_saved\_run.tcl} and the XDC.
\textit{Handoff:} \texttt{submission/vivado/} holds \texttt{neuroedge.xsa},
\texttt{neuroedge.bit}, \texttt{demo.elf} and the routed reports, checked by
\texttt{SHA256SUMS}. \textit{MicroBlaze code:} \texttt{software/fpga/} and
\texttt{hardware/vitis/build\_firmware.tcl}. \textit{Golden model:}
\texttt{neuroedge/}, \texttt{artifacts/eeg\_demo/}, \texttt{scripts/}.
\textit{Board evidence:} UART and XSDB logs in
\texttt{reports/verification/}. The release \texttt{four-record-demo-v1}
bundles the clips, bitstream, ELF and runner; EDF files are not committed, and
\texttt{scripts/prepare\_demo\_records.py} rebuilds the clips from
PhysioNet~\cite{guttag2010chbmit} and checks their hashes.\par}
\smallskip
\noindent\begin{minipage}{\columnwidth}
\scriptsize
\begin{verbatim}
cd submission && shasum -a 256 -c SHA256SUMS && cd ..
python3 -m scripts.verify_fpga_c1             # V0-V2
cd demo && python3 run.py --uart /dev/ttyUSB1 \
       --record chb01_26
\end{verbatim}
\end{minipage}\par

\subsection{Project Website: FPGA Web Dashboard}\label{a:web}
\begin{figure}[!h]
\centering
\includegraphics[width=0.84\columnwidth]{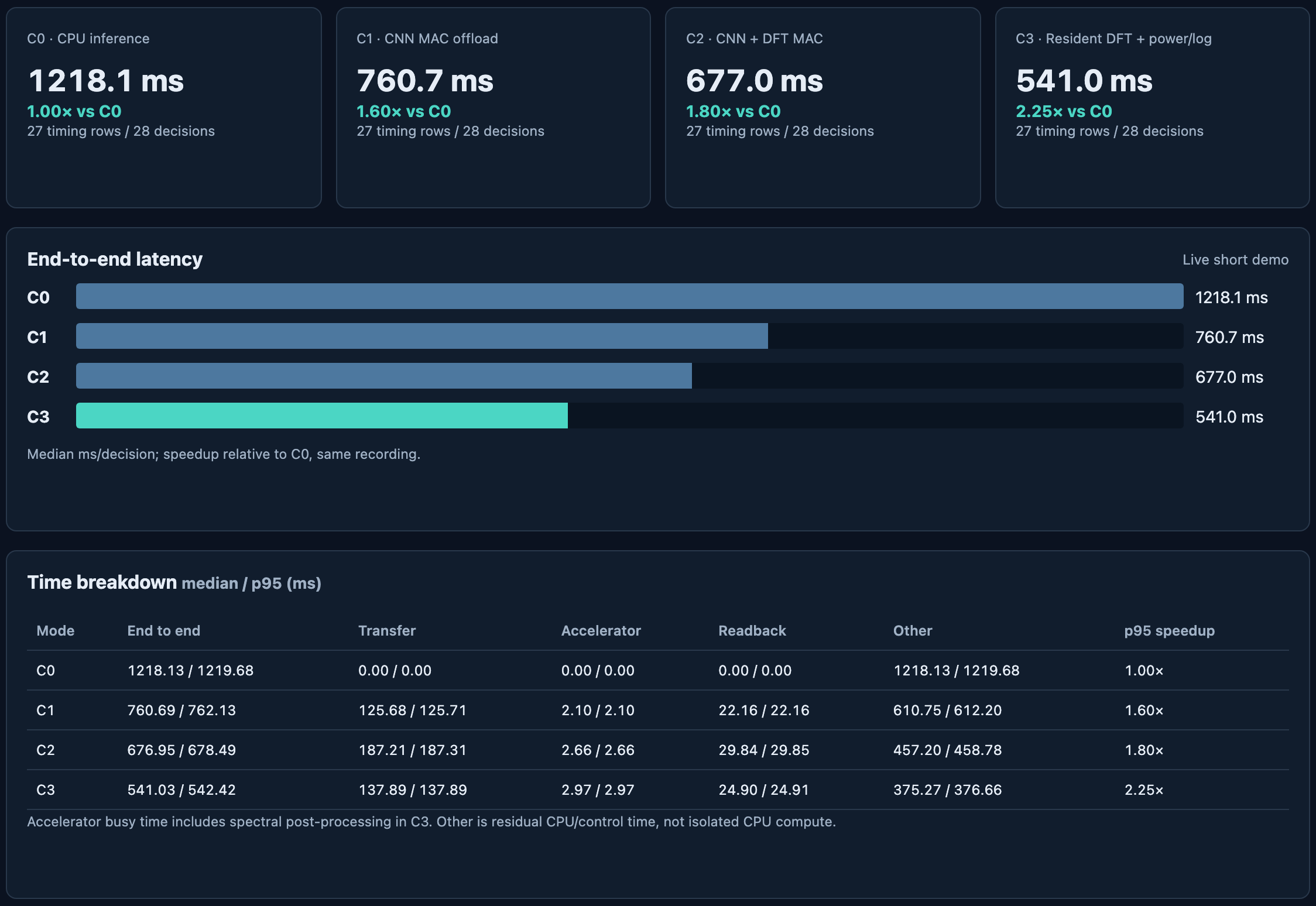}\\[-1pt]
{\scriptsize (a) Per-mode medians, speedups and the median/p95 time breakdown}\\[4pt]
\includegraphics[width=0.84\columnwidth]{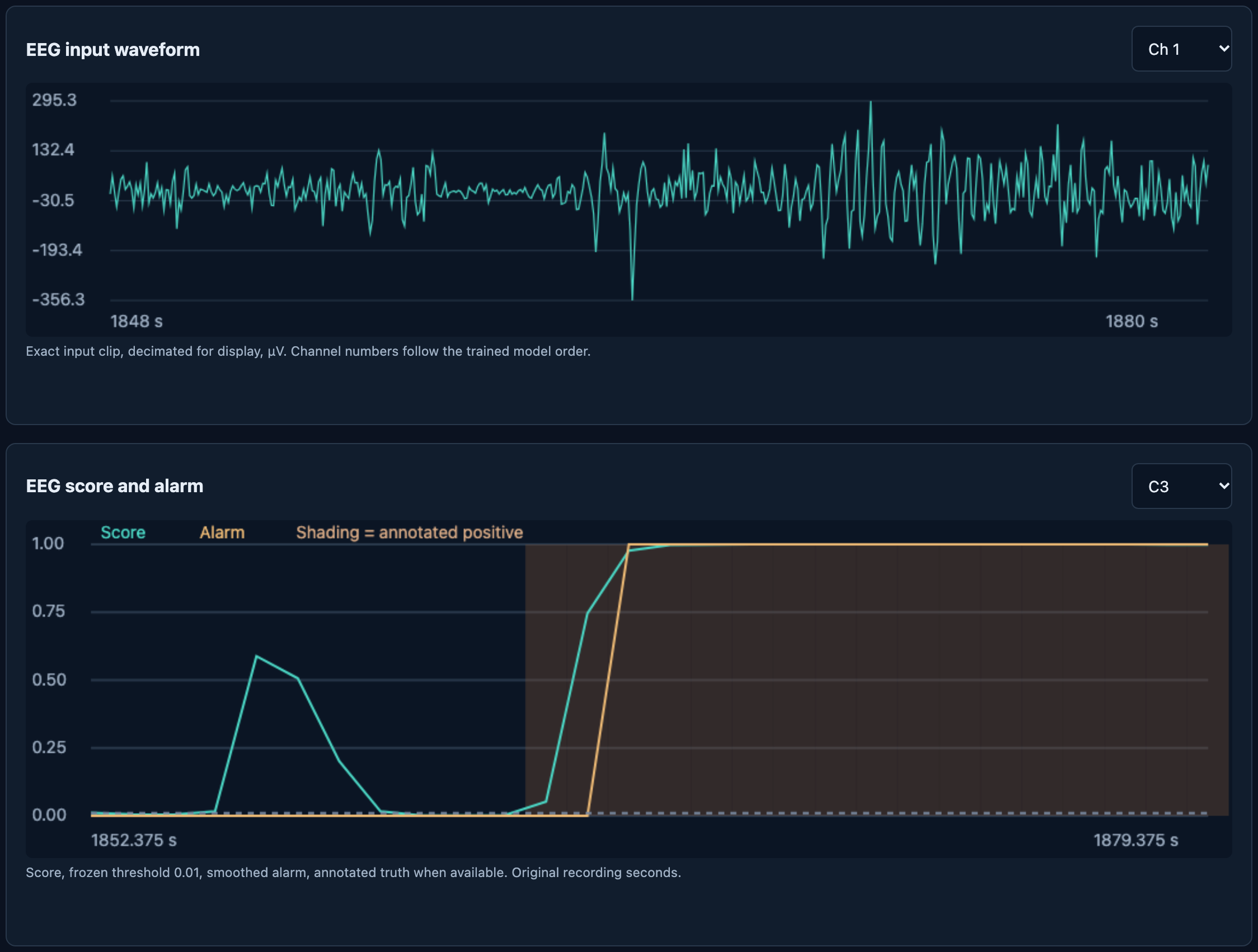}\\[-1pt]
{\scriptsize (b) EEG input (channel 1) and the C3 score and smoothed alarm}\\[4pt]
\includegraphics[width=0.84\columnwidth]{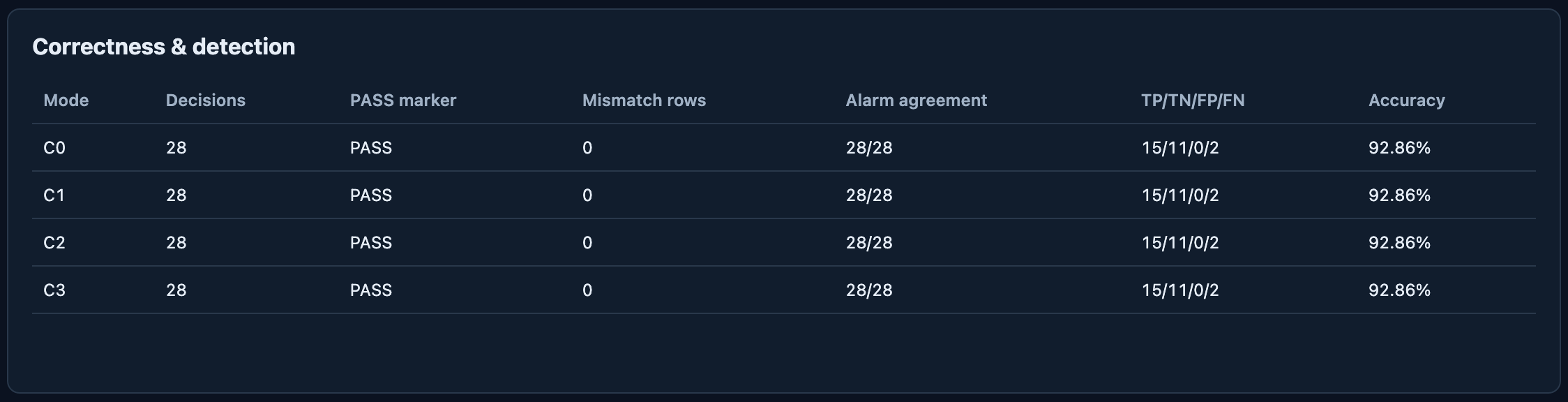}\\[-1pt]
{\scriptsize (c) Per-mode PASS markers, alarm agreement and confusion counts}
\caption{Web dashboard, live board run on held-out chb01\_26. In (b), shading
marks annotated seizure windows; the alarm rises two windows after the
annotated onset, the two false negatives in (c). The early score excursion
falls in the start-up period (10-s scoring gate, then a full five-decision
history) and raises no alarm.}\label{f:web}
\end{figure}

\texttt{web/dashboard/} is a local web console that runs the board campaign
from a browser. A Python server reaches the lab workstation over SSH, checks
the bitstream and ELF hashes (a mismatch blocks programming), runs all four
modes on a built-in clip or an uploaded 32-s BIN/EDF excerpt, and tails the
UART and debugger logs. Its parser applies the row checks of
Section~\ref{s:prof} and keeps historical results apart from live runs; its
EDF converter reproduces the four clips byte for byte. In the live run of
Fig.~\ref{f:web}, every median lies within 0.1\% of Table~\ref{t:summary}.

\subsection{Use of AI Tools}
OpenAI Codex and ChatGPT assisted with web development and deployment.

% =====================================================================
\bibliographystyle{IEEEtran}
\bibliography{references}

\end{document}